\documentclass[11pt]{article}
\usepackage[T1]{fontenc}
\usepackage{amsmath,amssymb,graphicx}
\usepackage[margin=1in]{geometry}
\usepackage{hyperref}
\title{Why Are Only Quadratic Irrationalities Observed in Quasi-Crystals?}
\author{L. S. Levitov\\\small\itshape L. D. Landau Institute for Theoretical Physics}
\date{April 1988}
\begin{document}
\maketitle

\begin{abstract}
We derive constraints on quasi-crystals from the assumption of energetic stability. For grid models, these constraints take a simple algebraic form (the SI-conditions), which we apply to planar tilings. The SI-conditions allow only quadratic irrationalities $a+b\sqrt D$ ($a$, $b$ and $D$ are rational numbers). Quasi-crystals with $n$-fold rotational symmetry are allowed only if $n=5,8,10,12$ (pentagonal, octagonal, decagonal and dodecagonal symmetries).
\end{abstract}
Over the last few years, approximately 20 quasi-crystalline materials have been discovered. However, the observed structures exhibit only four types of symmetry: 1) icosahedral [1]; 2) decagonal [2]; 3) dodecagonal [3]; 4) octagonal [4]. Quasi-crystals are incommensurate structures, whose atomic ordering is governed by irrational numbers. For symmetries 1)--4), these numbers are $\sqrt5$, $\sqrt3$, $\sqrt2$. The striking feature is that \emph{they are all quadratic irrationalities}. This may not be accidental, but rather a reflection of a general law. The results of this work support this expectation and demonstrate the importance of quadratic irrationalities for quasi-crystals.

We begin by outlining our approach. It is well known that quasi-crystals have additional Goldstone modes, known as phasons [5--7]. Uniform phason transformations change the structure without changing its total energy. In this work we study energy variations caused by \emph{nonuniform} phason transformations. We show that the energy change cannot always be positive when the irrationality underlying the quasi-crystal is not quadratic. Thus, only quasi-crystals based on quadratic irrationalities can be stable.

Here we study only two-dimensional quasi-crystals (generalizations to three-dimensional structures are discussed later). We further restrict ourselves to grid models of quasi-crystals. Tilings of the plane with parallelograms generated by grids were discovered by de Bruijn [8] and subsequently discussed extensively (see, e.g., [9]). Although this is only a model, it exhibits many important properties of real quasi-crystals. It therefore provides a framework for an initial study of energetic stability.

\section{Uniform phason transformations}
Let us recall some useful definitions. A grid is defined as the set of points $\mathbf{x}=(x_1,x_2)$ in the plane $\mathbb R^2$ satisfying $f(\mathbf{x})=z+c$, where $f(\mathbf{x})=ax_1+bx_2$ is a linear function, $z$ takes all integer values, and $c$ is a ``phason parameter''. A pattern containing $N$ grids is generated by $N$ linear functions $f_i(\mathbf{x})=a_i x_1+b_i x_2$ and phason parameters $c_i$ ($i=1,\ldots,N$), where the $c_i$ are chosen so that no three grid lines intersect. The tiling corresponding to such a grid consists of parallelograms formed by pairs $(\mathbf e_j,\mathbf e_k)$ ($j<k$) of vectors $\mathbf e_i$ ($i=1,\ldots,N$), where each vector $\mathbf e_i$ is associated with the $i$-th grid and the parallelograms $(\mathbf e_j,\mathbf e_k)$ are associated with intersections of grid lines (for more details, see [8]). A uniform phason transformation of a grid pattern and the corresponding tiling is produced by changing the phason parameters $c_i$:
\begin{equation}c_i'=c_i+\delta c_i.\end{equation}
Transformation (1) changes the structure through elementary local rearrangements of the grid pattern and the corresponding tiling, as shown in fig. 1. We call each of these rearranging hexagons an \emph{elementary rearrangement system} (ERS). We are interested in the distribution of ERSs over the plane. If the phason shift $\delta c_i$ in (1) is small, i.e. $h=\max_i\{|\delta c_i|\}\ll1$, then the concentration of the hexagons where rearrangement occurs is also small. Their density, defined as the number of ERSs per unit area, is proportional to $h$.

\begin{figure}[htbp]
\begin{center}
\includegraphics[scale=1.6]{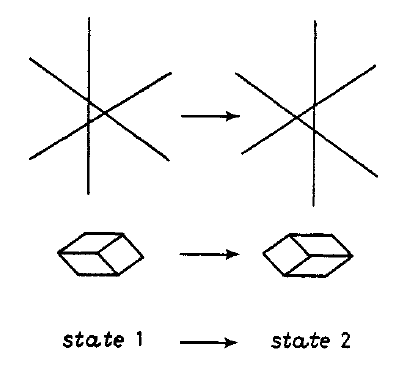}
\end{center}
\caption{Transformation of state 1 of an elementary rearrangement system (ERS) into state 2 under a small phason shift.}
\end{figure}
\begin{figure}[htbp]
\begin{center}
\includegraphics[scale=1.6]{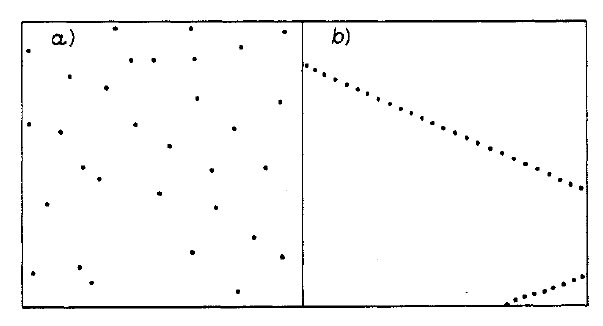}
\end{center}
\caption{Distribution of ERSs produced by a small phason shift over a large region of the plane for two cases: a) $f_1(\mathbf{x})=x_1$, $f_2(\mathbf{x})=x_2$, $f_3(\mathbf{x})=(\sqrt5+1)x_1/2+\sqrt3x_2/4$, $f_4(\mathbf{x})=0.5x_1+\sqrt7x_2/2$; b) $f_1(\mathbf{x})=x_1$, $f_2(\mathbf{x})=x_2$, $f_3(\mathbf{x})=\sqrt2x_1+(\sqrt2+2)x_2$, $f_4(\mathbf{x})=x_1+\sqrt2x_2/2$.}
\end{figure}
How do the separations of neighbouring ERSs depend on $h$? Various situations are possible (two of them are shown in fig. 2). For a generic choice of grid functions $f_i$, the distribution of ERSs resembles that in fig. 2a): as $h$ tends to zero, the minimum separation between neighbouring ERSs diverges. However, for special choices of $f_i$ (see sect. 4), the different situation depicted in fig. 2b) can arise: ERSs are arranged along parallel rows so that the distances between neighbouring rows are of order $h$, whereas the separations of neighbouring ERSs in each row do not depend on $h$.

\section{Isolated ERSs cannot occur in stable quasi-crystals}
In this section we show that the distributions of ERSs such as that in fig. 2a) are incompatible with energetic stability. Let us introduce a useful definition. For any $r>0$ and phason transformation (1), we call an ERS $r$-isolated if no other ERS lies within a circle of radius $r$ centred on its hexagon (see fig. 3).

Let us consider Hamiltonians defined on arbitrary tilings of the plane with parallelograms $(\mathbf e_i,\mathbf e_j)$ (not necessarily produced by grids), with a finite interaction radius $R$ (for more details on Hamiltonians, see, e.g., [10--12]). Suppose that the quasi-crystalline tiling considered here is a minimum-energy configuration of such a Hamiltonian. Suppose further that there exists a phason transformation (1) yielding $r$-isolated ERSs such that $r>R$. Our aim is to show that these two assumptions contradict each other.

For every $r$-isolated ERS with $r>R$, we define the energy change $\Delta E$ associated with it by $\Delta E=E_2-E_1$, where $E_1$ and $E_2$ are the interaction energies of states 1 and 2 of the ERS with their surroundings.
\begin{figure}[htbp]
\begin{center}
\includegraphics[scale=1.6]{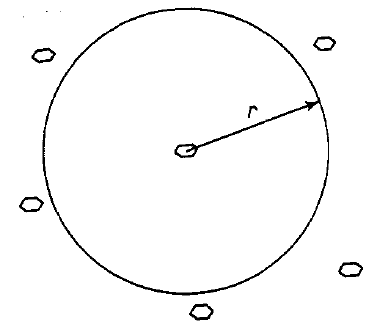}
\end{center}
\caption{An $r$-isolated ERS.}\end{figure}
We note that the energy change $\Delta E$ is well defined only for $r$-isolated ERSs with $r>R$. If $r<R$, two ERSs may interact directly, and the contribution of their interaction energy to $\Delta E$ cannot be assigned unambiguously.
We also note that for generic Hamiltonians and tilings, the energy change $\Delta E$ is nonzero, since the local surroundings of an ERS have no special symmetry that would guarantee $E_1=E_2$.

It is known that uniform phason transformations do not change the total energy of the tiling (the Goldstone mode property). To examine this statement more closely, we consider local energy changes. We use three properties of ERSs that follow directly from the quasiperiodicity of the tiling.
\begin{enumerate}
\item Let us call two $r$-isolated ERSs identical if a) the $r$-surroundings of their hexagons coincide and b) their states 1 coincide (and hence their states 2 coincide as well). For every $r$-isolated ERS one can find infinitely many other ERSs identical with it. The concentration of such ERSs in the tiling is of order $h$.
\item Let us choose an arbitrary $r$-isolated ERS (denote it ERS$'$). One can find another ERS in the tiling (denote it ERS$''$) such that a) the surroundings of the hexagons of ERS$'$ and ERS$''$ contained in the circle of radius $r$ centred at the middle of the hexagons coincide; b) state 1 of ERS$'$ coincides with state 2 of ERS$''$ (consequently, state 2 of ERS$'$ coincides with state 1 of ERS$''$).
\item The concentrations $n'$ and $n''$ of the $r$-isolated ERSs identical with ERS$'$ and ERS$''$, respectively, are equal: $n'=n''$.
\end{enumerate}
Suppose that $r>R$ ($R$ is the interaction radius of the Hamiltonian). We can calculate the energy changes $\Delta E'$ and $\Delta E''$ corresponding to ERS$'$ and ERS$''$. Since $\Delta E'=-\Delta E''$, we see that the contribution $n'\Delta E'+n''\Delta E''$ of these ERSs to the energy change per unit area caused by the phason transformation (1) is identically zero (in accordance with the Goldstone property). However, the energy flow is strongly nonlocal since $\Delta E\ne0$.

We can now establish that the above assumptions are incompatible. Suppose that $\Delta E'>0$ (if $\Delta E'<0$, interchange ERS$'$ and ERS$''$). Let us introduce a \emph{nonuniform phason transformation} such that a) the transformation coincides with the uniform one everywhere outside the $r$-circles surrounding the ERSs identical with ERS$'$; b) no rearrangement is performed inside the $r$-circles, i.e. all the ERSs identical with ERS$'$ remain in the state 1. This transformation produces a negative energy change, contradicting the minimum-energy assumption. We have shown that
\begin{equation}\begin{minipage}{.84\linewidth}\centering if a quasi-crystal is a ground state of a Hamiltonian with interaction radius $R$, then no $r$-isolated ERSs with $r>R$ can occur in it.\end{minipage}\end{equation}
This result is valid not only for grid models of quasi-crystals but for \emph{all models}, since the proof relies only on quasiperiodicity. However, we shall see in the next section that its application to grid models yields many deep geometrical consequences.

\section{Second-intersection conditions and quadratic irrationalities}
Experiments with randomly chosen grid functions suggest that, in a typical case, the ERS distribution resembles that in fig. 2a), and condition (2) cannot hold for any interaction radius $R$. As the maximum phason shift $h$ decreases, the density of ERSs also decreases, making it possible to find an $r$-isolated ERS with sufficiently large $r$. Therefore, the absence of $r$-isolated ERSs with sufficiently large $r$ places a geometric constraint on the possible grid functions. This geometric condition can be expressed simply in algebraic form. To do so, we introduce the SI-conditions (SI means ``second intersection'').

Let us consider three linear functions $f_1,f_2,f_3$ and the grids $f_i(\mathbf{x})=z_i+c_i$ ($i=1,2,3$). Choose the parameters $c_i$ so that three grid lines have a common point $\mathbf{x}_1$ (with corresponding integers $z_i=z_i^1$, $i=1,2,3$). Suppose that a second intersection point $\mathbf{x}_2$ of the grid lines exists ($z_i=z_i^2$ ($i=1,2,3$)).

Notably, in this case all $\mathbf{x}_k=(1-k)\mathbf{x}_1+k\mathbf{x}_2$ are also intersection points, with corresponding integers $z_i^k=(1-k)z_i^1+kz_i^2$, for integer $k$.

The existence of a second-intersection point $\mathbf{x}_2$ is equivalent to the existence of a nonzero solution of three equations
\begin{equation}f_1(\mathbf{x})=m_1,\quad f_2(\mathbf{x})=m_2,\quad f_3(\mathbf{x})=m_3,\end{equation}
where $m_i=z_i^2-z_i^1$ are integers. For randomly chosen $f_i$ and $m_i$, eqs. (3) generally have no nonzero solution, since there are more equations than variables. If integers $m_i$ can be found for which a nonzero solution exists, we say that \emph{three functions $f_1,f_2,f_3$ satisfy an SI-condition}. Another useful form of the SI-condition (3) is
\begin{equation}\det\begin{vmatrix}a_1&b_2&m_3\\a_1&b_2&m_3\\a_1&b_2&m_3\end{vmatrix}=0.\end{equation}
SI-conditions were used previously in [10] to study local rules for quasi-crystals.

Now we apply SI-conditions to the problem of the existence of isolated ERSs in the tiling produced by grids. Suppose that the SI-condition (4) is satisfied for every triplet $(f_i,f_j,f_k)$ of grid functions ($i,j,k=1,\ldots,N$, $i<j<k$). In this case, there are no $r$-isolated ERSs for sufficiently large $r$, even when the maximum phason shift $h$ is very small: all ERSs are arranged in rows, and the separation between neighbouring ERSs in each row is independent of $h$ (as in fig. 2b)). Moreover, a less obvious assertion holds: \emph{If the SI-condition is not satisfied for at least one triplet $(f_i,f_j,f_k)$ of grid functions, then for an arbitrarily large $r_0$ one can find a sufficiently small phason shift (1) that produces $r$-isolated ERSs with $r>r_0$.} This statement means that SI-conditions are not only sufficient but also necessary for the absence of $r$-isolated ERSs with large $r$ (for the proof, see [10, 11]).

Each SI-condition is an algebraic constraint on the grid functions $f_i$ ($i=1,\ldots,N$). The number of distinct SI-constraints equals the number of distinct triplets, $C_N^3=N(N-1)(N-2)/6$. What is the number of free parameters in the set of the grid functions? Choose $f_1$ and $f_2$ as new coordinates in $\mathbb R^2$: $x'_1=f_1(\mathbf{x})$, $x'_2=f_2(\mathbf{x})$ (this eliminates the freedom to change coordinates, which does not affect the topology of the grid pattern and hence of the tiling). The remaining $f_i$ ($i=3,\ldots,N$) can be expressed as linear combinations of $x'_1,x'_2$:
\begin{equation}f_i(\mathbf{x})=\lambda_i x'_1+\mu_i x'_2.\end{equation}
The number of free parameters in the grid functions is therefore $2(N-2)$. Since $C_N^3>2(N-2)$ for all $N>3$ the SI-conditions can yield nontrivial results and even \emph{completely define the grid functions}.

We first apply SI-conditions to $n$-fold symmetric tilings for which
\[f_k(\mathbf{x})=\cos(2\pi k/n)x_1+\sin(2\pi k/n)x_2\qquad(k=0,\ldots,n-1).\]
\noindent\emph{Remark 4.} -- In view of Remark 2, applying the SI-conditions to a particular tiling requires care: the tiling could be exceptional unless the local surroundings of its ERSs are checked for symmetry. One can show that these surroundings are indeed asymmetric for all $n>12$ and for $n=7$.

The SI-condition (9) applied to the triplet $(f_0,f_2,f_3)$ yields
\begin{equation}\det\begin{vmatrix}1&0&m_1\\\cos(2\alpha)&\sin(2\alpha)&m_2\\\cos(3\alpha)&\sin(3\alpha)&m_3\end{vmatrix}=0,\end{equation}
or simply $4m_2(\cos\alpha)^2-2m_3\cos\alpha-(m_1+m_2)=0$, where $\alpha=2\pi/n$ and $m_i$ are integers. Equation (6) means that $\cos(2\pi/n)$ is either a rational number or a quadratic irrationality $a+b\sqrt D$ ($a,b,D$ are rational numbers). Algebraic number theory shows that this is the case only if a) $n=3,4,6$ ($\cos(2\pi/n)$ is rational) or b) $n=5,8,10,12$ ($\cos(2\pi/n)$ is a quadratic irrationality). In case a), the tiling is periodic. In case b), we obtain quasiperiodic tilings with octagonal, pentagonal (or decagonal) and dodecagonal rotational symmetries (in remarkable agreement with the symmetries observed in experiments).

Now we apply SI-conditions to the tilings generated by four grid functions ($N=4$). According to (5) we can choose coordinates so that $f_1(\mathbf{x})=x_1$, $f_2(\mathbf{x})=x_2$, $f_3(\mathbf{x})=ax_1+bx_2$, $f_4(\mathbf{x})=cx_1+dx_2$. The SI-conditions for the triplets $(f_1,f_2,f_3)$, $(f_1,f_2,f_4)$, $(f_1,f_3,f_4)$, $(f_2,f_3,f_4)$ are given by
\begin{equation}\left\{\begin{aligned}
\det\begin{vmatrix}1&0&m_1\\0&1&m_2\\a&b&m_3\end{vmatrix}&=0,&\det\begin{vmatrix}1&0&n_1\\0&1&n_2\\c&d&n_3\end{vmatrix}&=0,\\
\det\begin{vmatrix}1&0&p_1\\a&b&p_2\\c&d&p_3\end{vmatrix}&=0,&\det\begin{vmatrix}0&1&q_1\\a&b&q_2\\c&d&q_3\end{vmatrix}&=0,
\end{aligned}\right.\end{equation}
($m_i,n_i,p_i,q_i$ are integers). Conditions (7) can be viewed as equations for the unknowns $a,b,c,d$. The number of equations equals the number of variables. Simple algebra shows that \emph{if the four equations (7) are independent, they require $a,b,c,d$ to be quadratic irrationalities}. Thus, in nonexceptional cases, the SI-conditions allow no irrationalities other than quadratic ones. For $N>4$, we again obtain quadratic irrationalities: considering only the first four functions $f_1,f_2,f_3,f_4$ returns us to the $N=4$ case.

The only case in which the SI-conditions provide almost no information is $N=3$. Fortunately, in this case other methods are applicable (see [10--12]). It can be shown that there are no nonperiodic examples of stable quasi-crystals having $N=3$.

Finally, consider three-dimensional structures. For three-dimensional quasi-crystals, the results of sects. 2 and 3 remain valid without modification. SI-conditions can be obtained for grid-generated tilings of $\mathbb R^3$. However, unlike in two dimensions, their analysis yields cubic as well as quadratic irrationalities.

In conclusion, we have used the SI-constraints as \emph{necessary} conditions for the energetic stability of quasi-crystals. An interesting but difficult problem is to find \emph{sufficient} conditions: for example, to construct a Hamiltonian with finite-range interactions that enforces long-range quasi-crystalline order. We hope that the SI-conditions can help in the search for such Hamiltonians, as they have already helped in finding local rules [10, 11].

I am grateful to A. Yu. Kitaev, A. Shen and P. A. Kalugin for many stimulating discussions. I am also indebted to V. L. Pokrovsky, Ya. G. Sinai and S.-E. Burkov for their interest in this work and continued encouragement.

\end{document}